\documentclass[runningheads,orivec]{llncs}

\newif\ifanon
\anontrue   %
\makeatletter\@ifundefined{forcenamed}{}{\anonfalse}\makeatother

\usepackage[T1]{fontenc}
\usepackage{lmodern}  %
\usepackage{microtype}
\usepackage{xcolor}
\usepackage{graphicx}
\usepackage{amsmath,amssymb}
\usepackage{booktabs}
\usepackage{array}
\newcolumntype{L}[1]{>{\raggedright\arraybackslash}p{#1}}
\usepackage{enumitem}
\usepackage{xurl} %
\usepackage[hidelinks]{hyperref}
\AddToHook{env/table/begin}{\setlength{\belowcaptionskip}{6pt}}
\newcommand{\bps}{\,bp}

\newcommand{\decoder}{\ifanon{} (name and link withheld for review)\else{} (Tembri\footnote{\url{https://github.com/TLMlabs/tembri}})\fi}
\newcommand{\pipeline}{\ifanon a decoder we built for this study and release as open source (link withheld for review)\else Tembri, a decoder we built for this study and release as open source (\url{https://github.com/TLMlabs/tembri})\fi}

\begin{document}

\title{A Two-Sided Market for Priority after a PropAMM Update on Ethereum: Empirical Evidence and Design}
\titlerunning{A Two-Sided Market for Priority after a PropAMM Update}
\ifanon
  \author{Anonymous submission}
  \authorrunning{Anonymous}
  \institute{}
\else
  \author{Duanyang Dan Guo\inst{1} \and Fan Zhang\inst{2} \and Brian Zhu\inst{3}}
  \authorrunning{D. Guo et al.}
  \institute{\!\!TLM Labs \and \!\!Yale University \and \!\!Columbia University\ifdefined\draftnote\\[4pt]\textcolor{red}{\draftnote}\fi}
\fi
\maketitle

\begin{abstract}
A PropAMM is an on-chain trading venue where the market maker provides quotes to incoming orders through signed updates. On Ethereum, block builders place the maker's latest quote update ahead of the swaps that use it. Over 30 days and nearly 93,000 fills, we measure what takers pay on Ethereum, with a decoder we build and release as open source. For quiet flow, a single-swap transaction costs 0.47\bps{} in spread and 0.57\bps{} in builder payments, for a combined cost of 1.04\bps{}, below costs for similar flow on Uniswap v3 for trades under \$100,000. A trade's position after the update matters for both execution prices and builder payments: a later fill's execution cost rises by 0.08 to 0.66\bps{}, depending on the venue, per \$10,000 traded ahead of it. Across neighboring fills, the earlier transaction pays the builder more in 44\% of pairs examined and less in 25\%. One payment to the builder buys both inclusion and priority, so a taker that trades later can at best pay less; it is never paid for waiting.

We propose a market for execution priority after a maker update, run by the builder under rules the maker publishes. Takers valuing early positions place bids for priority, while takers willing to trade later post a minimum rebate they would accept for giving up priority. The bids fund the rebates, so takers that wait are paid for it, and the builder keeps the rest. The auction can run alongside existing builder arrangements, giving makers a way to reach additional builders and to negotiate the volume fee with them. We use observed payments to estimate how much additional volume an incumbent builder such as Titan would need to be better off by adopting the auction.

\keywords{DeFi $\cdot$ PropAMM $\cdot$ MEV $\cdot$ transaction cost $\cdot$ priority fee}
\end{abstract}

\section{Introduction}
\label{sec:intro}

Proprietary automated market makers (PropAMMs) are blockchain-based exchanges where a single operator actively provides quotes for incoming orders based on off-chain predictive models and oracle price feeds.
PropAMMs first appeared and rapidly expanded on Solana, where low transaction fees and short slot times made it practical for market makers to refresh their on-chain quotes as prices moved on external exchanges. Solmaz, Heimbach and Milionis~\cite{solmaz2026active} measure them for a year on Solana, Base and Monad, where on quiet flow a PropAMM taker pays a half-spread of 0.26\bps{} on Solana and 1.26\bps{} on Base, against 2.59 and 1.38\bps{} on AMMs. PropAMMs launched on Ethereum in May 2026, and under proposer–builder separation, builders choose the transaction order in the blocks they assemble, making PropAMMs on Ethereum heavily dependent on builders to place maker updates ahead of incoming swaps. Builders on Ethereum (e.g., Titan) thus have a high level of discretion in establishing rules for makers and takers on PropAMMs. 

We build a decoder for Ethereum PropAMMs, released as open source, and use it to study more than 90,000 fills over 30 days from nine deployments across eight Ethereum PropAMM venues, measuring how execution prices and payments to builders vary with a swap’s position after a maker update. Whereas Solmaz, Heimbach and Milionis~\cite{solmaz2026active} compare half-spreads for quiet flow and analyze priority fees separately, we measure execution-price spreads and reconstruct payments to builders from priority fees and direct transfers, allowing us to examine how execution prices and builder payments vary with swap position post-update.

Currently, makers stream signed updates to builders, who then place the latest update immediately before the first trade on the pool (including it only if a trade follows) and accept a trade only if it arrived at least 50\,ms before the update~\cite{titandocs,neuder2026today}. Titan offers this format in a testing phase, for an unpublished volume fee it sets per pair; Quasar, BuilderNet and bombora offer similar procedures (\S\ref{sec:background}). These builders built 86\% of blocks over our 30 days and carried all but 56 of 92,627 fills.

Once a maker updates its quote, the builder determines who trades against it first. Earlier swaps can move the pool price against later takers on the same side, and the cost of going later varies across traders. An arbitrageur trading against a stale quote on another venue may lose the opportunity if another swap goes first, whereas a small taker in a pool with little price impact may be willing to wait. \ifanon\else We call this willingness to yield priority \emph{temporal liquidity}~\cite{guo2026tlc}.\fi Our data show that payments to builders are substantial and vary with execution order. 

\paragraph{Thesis.} One payment to the builder buys two things: inclusion, and priority right after the update. The market for priority is one-sided: the builder collects the payment, and a taker that trades later gets a worse point on the maker's curve and receives nothing. Such a taker may pay the builder less, but it is never paid for waiting. We propose a two-sided market that prices priority separately from inclusion, so that takers that wait can be paid for it. Takers seeking an early position bid for rank. Takers willing to trade later sign the minimum rebate they would accept, capped at what they pay the builder. The early bids fund the rebates, and the builder keeps the remainder. The builder runs the market, since only it orders the block, under rules the maker publishes; the maker chooses which builders receive its updates, and the pool checks the order of the swaps it receives.

\paragraph{Our Contributions.}
\begin{itemize}
  \item \textbf{Empirical evidence on what takers pay and the price of priority.} We measure execution prices, priority fees, and direct transfers to builders, to our knowledge the first such measurement for PropAMMs on Ethereum. For quiet single-swap flow, spread plus builder payments average 1.04\bps{} on Ethereum PropAMMs, of which 0.57\bps{} goes to the builder; for trades under \$100k this is 0.84\bps{}, against 1.86\bps{} on Uniswap v3. A later fill's execution cost rises by 0.08 to 0.66\bps{}, depending on the venue, per \$10,000 traded ahead of it. Among consecutive fills in the same block, venue, and token pair, the earlier transaction pays the builder more per unit of gas in 44\% of pairs and less in 25\%. We estimate an upper bound on the share of taker payments attributable to the first position of 22\% for Titan and BuilderNet and 30\% for Quasar.
  \item \textbf{A two-sided auction for execution priority.} We design an auction in which takers can bid to go early or ask to be paid to go later. Builders run the auction under rules the maker publishes. We specify how builders rank bids and fund rebates, which ordering rules the pool can check, and how builders settle rebates.
  \item \textbf{An adoption path and the volume at which the incumbent gains.} The auction can run alongside existing arrangements, allowing makers to work with additional builders and compare outcomes across the two schemes. Builders are paid by takers that bid for an early position, and the maker can send its updates to any listed builder, so the maker can negotiate the volume fee with builders. Lower costs for takers who wait can bring in cost-sensitive flow. We estimate the scale of potential flow in the 14\% of blocks that rarely carry PropAMM fills and calculate how much additional volume an incumbent builder such as Titan would need to be better off by adopting the auction.
  \item \textbf{An open-source decoder for Ethereum PropAMMs.} We build and release as open source a decoder\decoder{} that covers nine deployments across eight venues and about 96\% of their swap logs. It links fills to maker updates where those updates can be decoded and attributes blocks and payments to builders, supporting our analysis of CEX markouts, taker classes, and execution order.
\end{itemize}

\section{Background}
\label{sec:background}

\paragraph{PropAMMs and their growth.} A PropAMM trades against inventory supplied by a single market maker. Its smart contract prices and executes swaps using parameters that the maker can update independently of trading, as opposed to traditional AMMs, letting the maker respond to price changes on external exchanges before stale quotes are picked off. The concept first gained traction on Solana, where PropAMMs account for more than half of SOL/USDC volume, and has since spread to Base and Monad~\cite{solmaz2026active}. PropAMMs launched on Ethereum in May 2026, with weekly volume reaching \$1.15 billion in late August, about 10\% of reported Ethereum DEX volume. In the week of September 14--20, FermiSwap and Metric traded \$280 million and \$178 million, respectively, compared with \$6.0 billion on Uniswap~\cite{neuder2026today}.

\paragraph{Block building and quote freshness on Ethereum.} Active quoting requires both timely updates and control over whether they execute before incoming swaps. On Solana, short execution batches and inexpensive updates let makers compete for priority by bidding a high fee per compute unit on relatively lightweight update transactions~\cite{solmaz2026active,neuder2026today}. However, on Ethereum, prices can move materially during a 12-second slot, and builders decide which transactions to include and how to order them in the candidate blocks they submit to proposers. Makers thus stream signed quote updates off-chain to participating builders, who then use their own criteria to determine inclusion and ordering. ERC-8324, a draft Priority Update Registry~\cite{erc8324}, gives PropAMM pools a shared interface for reading authorized, short-lived quote updates. Builders select the latest applicable update and place it ahead of the swaps that use it.

\paragraph{Titan's PropAMM scheme.} Titan, the largest builder by block share~\cite{titandocs,neuder2026today}, offers makers four guarantees: the latest update is placed before any included trade on the pool (\textit{maker priority}); a taker may trade against an update only if the builder received the taker's transaction at least 50\,ms before the update; makers are requested to requote every 50\,ms, and quotes not refreshed for 400\,ms are evicted (\textit{freshness}); updates go on chain only if a trade follows (\textit{conditional inclusion}); and each maker's update is inserted once per block, so later trades on the pool trade against the state earlier ones leave (\textit{one update per block}). Takers send bundles, which the builder orders by its usual algorithm (e.g., greedy by fee per gas~\cite{neuder2026today}). Makers pay no priority fee but a volume fee on fills set per pair.\footnote{The scheme is in an initial testing phase where fees are discounted and unpublished while Titan collects data on spreads, fills and markouts, and it expects to publish a fee schedule later~\cite{titandocs}. Quasar and BuilderNet have adopted the interface~\cite{neuder2026today}, and bombora carries paired updates and fills~\cite{fuller2026propamms}.} Note that these guarantees are not protocol-enforced.

\paragraph{Related Literature.} Our paper connects the empirical study of PropAMMs with research on transaction ordering, builder competition, and market microstructure. Solmaz et al.~\cite{solmaz2026active} measure PropAMMs on Solana, Base, and Monad. We extend the empirical analysis to Ethereum and account for takers' payments to block producers alongside execution prices. Neuder and Bahrani~\cite{neuder2026propamms,neuder2026today} describe Ethereum's builder-mediated implementation, Fuller~\cite{fuller2026propamms} documents its launch, and 0x~\cite{zerox2026shenanigans} examines fills at prices worse than quotes on Base. This dependence on builders connects PropAMMs to work on application-level control over ordering. MEV taxes~\cite{robinson2024priority} let contracts capture priority value under competitive priority ordering, whose applicability on L1 the authors question. Verifiable sequencing rules~\cite{ferreira2023credible} and contract-specified priorities~\cite{durvasula2026mps} constrain execution order, while Chainlink SVR~\cite{chainlinksvr}, MEV-Share~\cite{mevshare}, MEV Blocker~\cite{mevblocker}, and Angstrom~\cite{angstrom} return ordering value to applications or their users, and am-AMM~\cite{adams2024amamm} uses an auction to capture it. Our design introduces bids for early execution and rebate asks from takers willing to execute later after the same maker update, with ordering checked by the pool. Its adoption also depends on builder competition. Empirical studies link builder concentration to private and exclusive order flow~\cite{oz2024wins,yang2024decentralization}, and Gupta et al.~\cite{gupta2023centralizing} model how access to private flow creates an advantage in block auctions. Maker updates provide another source of such flow. Bahrani et al.~\cite{bahrani2024tfm} study fee mechanisms for block producers and searchers competing over MEV. The economic motivation draws on asymmetric delays~\cite{brolley2020latency}, last look~\cite{oomen2017lastlook,cartea2019lastlook}, latency races~\cite{budish2015hft,aquilina2022arms}, and make/take fees~\cite{foucault2013liquidity,malinova2015subsidizing}.\ifanon\else{} In earlier work we proposed a two-sided fee for EIP-1559 admission~\cite{guo2026tlc}; here the market prices execution priority among takers trading after a PropAMM update within the same block.\fi
\section{Data and Methodology}
\label{sec:data}

Our sample period is 30 days, from 10 September to 9 October 2026. We decode transactions from PropAMMs on Ethereum with \pipeline{}. We cover nine deployments across eight venues: FermiSwap, El Zorro, Tempest, Metric, bopAMM (the current and an earlier deployment), Park, Goliath, and Kipseli. Blocks, transactions, logs, native ETH transfers and call traces come from Xatu (ethPandaOps), contract identities from Sourcify, and public-mempool sightings from the Flashbots Mempool Dumpster. The reference price is the last-traded price in Binance one-second ETH/USDT klines, with USDC prices converted via USDC/USDT.

\paragraph{Fills and updates.} Our venues emit the same \texttt{Swapped} event, and the decoder produces address-event pairs that we review against verified source or token transfers (Appendix~\ref{app:venues}). These cover about 96\% of \texttt{Swapped} logs: 92,627 fills, of which 69,827 trade WETH against a stablecoin and are priced. We count updates as writes to the ERC-8324 registry (at top level or as internal calls) and the pricing-engine log for FermiSwap; updates for Metric, Park, Goliath and an earlier bopAMM deployment are not decoded. Each fill is paired with the latest update for its pool (for FermiSwap, its market) in an earlier transaction of the same block; a fill without a decoded update is kept in the denominator.

\paragraph{Markouts and flow.} We compute the $t$-second markout as $s\,(P(t) - p_{\text{fill}})/p_{\text{fill}}$ in basis points, where $P(t)$ is the last-traded price at the reference venue (Binance) $t$ seconds after the fill and $p_{\text{fill}}$ is the execution price. We use the convention that $s = +1$ for a WETH buy, so a positive value means the taker gained; horizon 0 is the block timestamp. The taker's \textit{half-spread} is the negative of the 0-second markout. Following~\cite{solmaz2026active}, we call a fill \emph{quiet} when the reference price moves less than 1\bps{} from 5\,s before to 1\,s after the block timestamp, and \emph{moving} otherwise. We report per-fill means and notional-weighted means under those names with standard errors.

\paragraph{Builders and payments.} We extract the builder for each block from the block's \texttt{extraData} field, with the fee recipient recorded as well. A transaction pays the builder its priority fee and its \emph{direct transfers}, ETH sent to the fee recipient inside the transaction, excluding transfers sent by the fee recipient. Payments cover the whole transaction, including any other swaps, so we also report \emph{single-swap} transactions: those containing exactly one swap on the focal venue and no other detected DEX swaps. This classification is limited to the venues covered by our swap detector, including Uniswap, Curve and Balancer. Swaps on unmonitored venues or legs on centralized exchanges may go undetected.
We report single-swap transactions separately because their payments are easier to attribute to the PropAMM trade. These transactions also involve a different mix of takers, so differences from the full sample can reflect both who trades and which swaps the payment covers. When the block’s fee recipient sends the final transaction, we count that transfer as a payment to the proposer. Otherwise, we treat the fee recipient as the proposer. We classify takers, using transaction structure and a manually reviewed list of known contracts, into the following groups: aggregators, CoW protocol, ERC-4337 EntryPoint contracts, EIP-7702 delegated accounts, and unverified contracts. Appendix~\ref{app:venues} describes the classification procedure.

\section{Empirical Results}

\subsection{Execution Costs and Markouts}
\label{sec:execution}

We measure what a fill pays the maker, as its markout against a contemporaneous CEX reference price, and how its price depends on its position after the update. Matching updates to fills within a block gives their on-chain order; registry-based pools apply venue-specific timestamp rules to updates~\cite{erc8324}, and El Zorro, bopAMM and Kipseli require the update to carry the current block's timestamp.

\paragraph{One update per market per block.} No market was updated twice in a block in 30 days, as guaranteed by Titan's scheme. Every later fill on a market trades against the state earlier fills left, and 17\% of fills (16,000 of 92,627) trade after an earlier fill on the same market in their block. Across the four venues with decodable updates, a later fill in the same direction pays more in proportion to the notional earlier fills took on that side, at fixed own size (Table~\ref{tab:place}): per \$10k, 0.08\bps{} at FermiSwap, 0.29 at Tempest, 0.42 at El Zorro and 0.66 at Kipseli. The medians are near zero at FermiSwap, Tempest and El Zorro, and 86\% of later fills at Tempest are within 0.01\bps{} of the first, so a later position costs little behind a small earlier fill.
Going later can also cost the fill itself. Alongside 455 later fill transactions at Tempest, we observe 100 swap calls rejected for insufficient liquidity after an earlier fill on the pool. Nearly all of those rejected calls occurred within transactions that still succeeded. Most other rejected calls involved routers attempting to trade against stale quotes.

\begin{table}[t]
\centering
\caption{A later fill after one update, same side, by venue, over 30 days (WETH/USDC and WETH/USDT). Gap: the later fill's price against the first fill's, in bp, positive when the later fill paid more. Slope: OLS coefficient of the gap on the notional earlier fills took on that side, per \$10k, at fixed own and first-fill size (standard error). Payment: median per gas of single-swap fill transactions, first and second in their market-block.}
\label{tab:place}
\begin{tabular}{lrrrrr}
\toprule
venue & later fills & median gap & within 0.01\bps{} & slope per \$10k & payment, gwei/gas \\
\midrule
FermiSwap & 7,289 & 0.02 & 45\% & 0.08 (0.001) & 0.054 / 0.010 \\
Tempest & 428 & 0.00 & 86\% & 0.29 (0.12) & 0.000 / 0.002 \\
El Zorro & 544 & $-0.01$ & 14\% & 0.42 (0.11) & 0.062 / 0.015 \\
Kipseli & 59 & 0.26 & 2\% & 0.66 (0.13) & (2 pairs) \\
\bottomrule
\end{tabular}
\end{table}

\paragraph{Takers pay 0.45\bps{} of half-spread and do not show signs of being informed.} %
Averaged over 30 daily means, the markout of WETH/stablecoin fills is $-0.45$\bps{} at the fill (SE 0.05), $-0.57$ at 60\,s and $-0.74$ at 300\,s. Pooled over all fills, the markouts are $-0.43$, $-0.58$ and $-0.78$, respectively; weighted by notional, the half-spread is 0.74\bps{} as larger fills have higher associated execution costs.
There is some variation between venues, with $-0.49$ (SE $0.03$) on Tempest and $-0.80$\bps{} on bopAMM (SE $0.09$) at the five venues with fills on 20 or more days. No class of taker has a positive mean markout at any horizon (Appendix~\ref{app:venues}), so there is no sign that the typical taker is informed. Across trade size buckets, the half-spreads are 0.51, 0.35, 0.35 and 1.69\bps{} corresponding to buckets of under \$1k, \$1k--\$10k, \$10k--\$100k and above \$100k, respectively. The largest size bucket has substantially higher execution costs. There are 469 fills above \$100k, comprising 0.7\% of fills but 18\% of notional. The half-spreads in this paper differ by weighting and sample: 0.45\bps{} is the mean of daily means per fill, 0.74\bps{} weights all fills by notional, 0.44\bps{} (Table~\ref{tab:payments}) weights single-swap transactions at Titan by notional, and the 0.47\bps{} in \S\ref{sec:evaluation} weights quiet single-swap transactions by notional.

\paragraph{Takers trade against the direction of reference price moves.} For flow following a pre-block price move, defined here as a CEX price move of more than 0.5\bps{} in the preceding 12\,s, 78.5\% of trades are in the opposite direction. This criterion differs from the quiet-flow definition in \S\ref{sec:data}.
For flow following a pre-block price move, PropAMM markouts stay between $-0.41$ and $-0.51$\bps{} while Uniswap v3 markouts grow from 0.09 to 4.42\bps{}, highlighting the ability of PropAMM quotes to follow external CEX price movements. These takers appear to be more sophisticated, with orders coming from unverified contracts called directly; they trade their own inventory (99\%), end with a gain and no token lost (74\%), and also swap on an AMM pool (89\%) with the PropAMM as the fresh side (resembling arbitrage transactions). These takers need the block position right after a PropAMM update the most, since the gap they trade closes when another taker trades first.

\paragraph{Fills arrive privately.} The Mempool Dumpster saw 47\% of all transactions on 2026-10-05 but 2.9\% of PropAMM fill transactions, almost all aggregator flow, and no fill was sandwiched on its PropAMM pool in 30 days. Takers reach the builder through bundles, which is how they pay it directly.

\subsection{Builder Fees and the Position Market}
\label{sec:builders}

Over 30 days and 215,040 blocks, Titan built 49.7\% of blocks and carried 67.5\% of the 92,627 fills; BuilderNet 15.4\% and 19.2\%; Quasar 17.7\% and 12.7\%; bombora 2.9\% and 0.5\%. All other builders together built 14.3\% of blocks and carried 56 fills. For each fill, a taker pays the builder through the priority fee and through ETH sent to the block's fee recipient inside the transaction (Table~\ref{tab:payments}). At Titan, fill transactions paid \$61.4k over 30 days, more than half of it as direct transfers, which a count of priority fees alone misses. Most also trade on other venues, and their payment buys those swaps too, so we state payments per dollar only for single-swap transactions: at Titan they paid the builder 0.58\bps{} along with 0.44\bps{} in half-spread.

\begin{table}[t]
\centering
\caption{What WETH/stablecoin PropAMM fill transactions paid builders over 30 days; bp of the transactions' PropAMM notional, for single-swap transactions only, since other transactions' payments also buy their other swaps. Spread: taker-signed markout at the fill times notional.}
\label{tab:payments}
\setlength{\tabcolsep}{4pt}
\begin{tabular}{lrrrrr}
\toprule
builder & notional & priority fee & direct transfers & to builder & spread \\
\midrule
\multicolumn{6}{l}{all fill transactions} \\
Titan & \$305M & \$28.8k & \$32.6k & & \\
BuilderNet & \$108M & \$11.9k & \$14.2k & & \\
Quasar & \$70M & \$5.3k & \$3.7k & & \\
\midrule
\multicolumn{6}{l}{single-swap transactions} \\
Titan & \$87M & \$3.2k & \$1.8k & 0.58\bps{} & 0.44\bps{} \\
BuilderNet & \$15M & \$1.1k & \$0.9k & 1.36\bps{} & 1.04\bps{} \\
Quasar & \$18M & \$0.9k & \$0.2k & 0.60\bps{} & 0.57\bps{} \\
\bottomrule
\end{tabular}
\end{table}

\paragraph{Payment decides the post-update order.}
Builders sort bundles by payment, so the result below partly holds by construction. We compare neighboring fill transactions in 8,917 market-blocks (by block, venue and token pair) with two or more fills (Table~\ref{tab:order}). By priority fee alone, the order appears to be random: in 47\% of pairs, both the first and later fills paid the same (mostly nothing) priority fee. Counting direct transfers, the earlier transaction paid more in 44\% of pairs and less in 25\%; among single-swap first transactions, the numbers change to 55\% against 23\%. The median first transaction paid 0.039 gwei per gas, against 0.010 for the one after it. For single-swap transactions, the first paid about five times the second at FermiSwap and El Zorro, while at Tempest, the median first and later transactions paid nothing in either position (Table~\ref{tab:place}).

\begin{table}[t]
\centering
\caption{Order of neighboring fill transactions after one update, 8,917 market-blocks. Payment per gas.}
\label{tab:order}
\begin{tabular}{lrrr}
\toprule
payment compared & earlier pays more & less & equal \\
\midrule
priority fee only & 26\% & 27\% & 47\% \\
priority fee + direct transfers & 44\% & 25\% & 31\% \\
single-swap first transaction (1,454 market-blocks) & 55\% & 23\% & 22\% \\
\bottomrule
\end{tabular}
\end{table}

\paragraph{The value of the post-update position.}
To estimate the premium that takers place on trading immediately after a PropAMM update, we bound the price of the early position by the first transaction's payment per gas above the median of transactions alone in their market-block (with the same builder, venue and single-swap flags), times its gas (Table~\ref{tab:earlyvalue}). At Titan this premium is at most \$15.8k over 30 days, 22\% of all PropAMM takers' payments. It is an upper bound, since payments cover the whole transaction and a first transaction may pay more for reasons other than its execution position.

\paragraph{How much reaches the proposer.}
\label{sec:proposer}
Builders bid for each slot through relays and the proposer takes the highest bid, so competition between builders passes most of a block's value to the proposer. Over 30 days, 70.5\% of payments to builders reached the proposer (4,169 of 5,914\,ETH): 71.8\% at Titan, 68.6\% at BuilderNet and 80.1\% at Quasar, and 69.7\% in blocks with PropAMM fills. If payments for the early position pass at this average rate, the builder keeps about 30\% of them, besides the makers' volume fee; the rate for an extra payment may differ.

\begin{table}[t]
\centering
\caption{Upper bound on the premium for the first position after an update.}
\label{tab:earlyvalue}
\begin{tabular}{lrrr}
\toprule
builder & all PropAMM taker payments & early-position premium & share \\
\midrule
Titan & \$71.0k & \$15.8k & 22\% \\
BuilderNet & \$29.7k & \$6.5k & 22\% \\
Quasar & \$10.5k & \$3.1k & 30\% \\
\bottomrule
\end{tabular}
\par\vspace*{8pt} %
\end{table}

\section{A Two-Sided Market for the Early Position}
\label{sec:twosided}

At most major Ethereum PropAMMs, the builder places a single maker update ahead of a market's fills in each block and determines their execution order. We call the first position after the update the \emph{early position}. Ethereum slots are 12 seconds apart, so an arbitrageur may need to trade in the current block before the opportunity disappears. It may also need to go first if an earlier fill would close the price gap. A taker hedging inventory may be willing to execute later in the same block or wait several blocks. This difference in urgency motivates a two-sided market for execution priority within a block. Because earlier fills can worsen prices for later takers on the same side, we define the early window separately for buys and sells.

\subsection{Economic Motivation}

\paragraph{Who wants an early position and who can wait?}
Arbitrageurs trading against a lagging AMM value the early position to capture arbitrage profits. A large taker can also benefit from going early, especially at venues such as El Zorro and Kipseli, where execution prices deteriorate more with the volume traded ahead (\S\ref{sec:execution}). Smaller takers whose execution prices fluctuate less than larger takers, as well as routers executing retail flow, may give up little by executing later. Thus, based on each taker's relative valuation of block position, one can pay for an early position and the other can receive a rebate for taking a later one.

\paragraph{From a one-sided to a two-sided market.}
Currently, takers that want the early position pay the builder, which sorts by payment, while takers that accept a later position trade at a worse point on the curve and receive nothing. We propose a two-sided market in which takers seeking the early position (priority \emph{consumers}) fund rebates for takers willing to execute later in the same block (priority \emph{providers}), with each rebate capped at the provider's payment to the builder. A mutually beneficial exchange is possible when a consumer's gain from going early exceeds a provider's cost of going later\ifanon\else, as in~\cite{guo2026tlc}\fi. The builder keeps the remainder and uses it to bid for the slot, as it does with today's priority payments. These rebates could attract additional flow from takers whose lower execution cost makes trading worthwhile, as we discuss later on.

\subsection{Implementing a Two-Sided Priority Market}
\label{sec:feepair}

Our design separates inclusion from position: the priority fee keeps paying for inclusion, while the early position and rebates are allocated separately. The builder remains the endpoint for makers and takers and must still win the slot.\ifanon\else{} A two-sided design for block space under EIP-1559, in a different setting, is in~\cite{guo2026tlc}.\fi

\paragraph{The maker's design space.}
\label{sec:maker}
The maker has some flexibility over the auction. It can choose (i) the \textit{early window size} $\chi$, the fraction of quoted depth reserved for priority buyers, (ii) the \textit{minimum payment $w$} per unit of gas required for eligibility, and (iii) possible last-look rules described in Appendix~\ref{sec:lastlook}.
The builder runs the auction, since only it orders the block, under rules the maker publishes; the maker chooses which builders receive its updates, and its pool contract checks the order of the swaps it receives. The pool applies the rules in blocks whose fee recipient is on the maker's published list. Builders join by accepting the rules and posting a bond, with violations subject to audit and penalties. Builders are paid by takers that bid for an early position, and the maker can send its updates to any listed builder, so the maker can negotiate the volume fee with builders. Access to maker flow helps builders compete for slots~\cite{oz2024wins,yang2024decentralization}, and several makers could share a menu through an extension of ERC-8324.

\paragraph{Inclusion and position.}
A taker's transaction carries its ordinary EIP-1559 fees and one optional signed field. A \emph{consumer} signs a \emph{position bid} $b_i$ in wei per dollar of notional for a position in the early window. A \emph{provider} signs a \emph{minimum rebate} $r_j$ per gas for trading after the window, on the same pool and side: the least it accepts and, if funded, exactly what it receives. The ask may not exceed what the provider pays the builder, $r_j \le t_j$, where $t_j$ is its priority fee per gas plus any direct payment it states in a signed payment statement; the pool rejects a larger ask. A taker that signs neither is \emph{neutral} and trades as today. Today a taker that can wait lowers its tip and risks exclusion; under the design it tips enough to be included and signs a rebate below its tip. If funded it pays the builder $t_j - r_j$ per gas, and if not it is an ordinary trade, so signing does not increase its payment to the builder, apart from additional gas costs.

\paragraph{Auction timeline.}
\label{sec:window}
The maker publishes a window size $\chi$, a minimum bid $w$, and a last-look rule. The early window is the first fraction $\chi \in \{5\%, 10\%, 20\%\}$ (for example) of the update's quoted depth $D$ on the side traded; depth is the unit, not a share of fills, because most contested market-blocks have only two transactions. A later fill pays about $\beta Q$ more per dollar, where $Q$ is the notional ahead of it and $\beta$ the venue's slope, so $\beta Q$ bounds what a bid per dollar for an earlier position is worth to a consumer and the fade a provider accepts.\footnote{The maker writes $D$ for each side into its update, from the price levels it already streams to Titan~\cite{titandocs}, so the pool reads the window $\chi D$ on chain.}
\begin{itemize}
    \item \textbf{Consumers: largest bid first.} Consumer $i$, with notional $q_i$ and gas used $g_i$, authorizes $c_i = b_i q_i$, an amount in wei, paid in ETH, since $b_i$ is in wei per dollar, and is eligible if $c_i \ge w g_i$, so every position sold pays at least its cost. The rules require the builder to take eligible consumers in decreasing order of $b_i$ (ties by transaction hash), admitting each whose notional fits in the remaining depth $\chi D$. The pool checks only that the consumers it sees are in that order and within $\chi D$; a builder can still leave out a higher bidder, and the maker's right to remove it from the list and its bond are meant to deter that. Ranking by bid per dollar means rank cannot be bought with size alone. Each admitted consumer pays its bid, $a_i = c_i$, sent in ETH with its trade and forwarded by the pool to the block's fee recipient, so it is returned if the trade reverts. A higher rank therefore costs more, and no other bid changes its charge.
    \item \textbf{Providers: smallest rebate first.} Providers are placed after the consumers in increasing order of their rebate $r_j$; provider $j$ uses gas $g_j$. They are funded in that order while $\sum_j r_j g_j \le C := \sum_i c_i$; $r_j$ is in wei per gas, so both sides are amounts in wei. A provider that asks less gets the earlier of the later positions. Let $R \le C$ be the total owed to funded providers.
    \item \textbf{The builder keeps the remainder.} The builder receives $C$, pays out $R$, and keeps $C - R$, which it can add to its bid for the slot.
\end{itemize}

\paragraph{Enforcement by the pool.}
\label{sec:poolcheck}
The pool reads the update from the registry and checks the order itself for potential violations of the auction rules. For example, in each block, the pool reverts a consumer swap if a neutral or provider swap has already executed on the same pool and side in that block.
Additional reverts could be caused by a consumer whose bid exceeds the previous consumer's, a consumer whose notional takes the consumers' total on that side above $\chi D$, a provider whose minimum rebate exceeds what it pays the builder, or a provider whose rebate is lower than the previous provider's. A builder thus cannot reorder consumers or providers, or place another trade ahead of the consumers, without losing those fills. 

\paragraph{Settlement.}
\label{sec:settlement}
The consumers' payments reach the builder within the block. Which providers are funded is known only from the block's receipts, so the builder pays them after the block, as MEV-Share~\cite{mevshare} refunds users today; anyone can check the payments against the receipts and signed fields. A false payment statement voids that provider's rebate, and an unpaid rebate is fined from the bond. If the block does not win the slot, nothing is paid or owed; a transaction that was not included can still land in a later block, where the pool checks it against that block's update. A provider must make a real trade at a later, worse price, so a fabricated provider costs its sender the fade and the base fee.

\paragraph{Properties.} Three properties hold by construction (\S\ref{sec:window}). Each consumer pays its own bid, so no other bid, inserted or not, changes its charge. No provider's payment to the builder becomes negative, since its rebate is at most what it pays the builder. Signing never raises what a provider pays the builder: if funded it pays $t_j - r_j$, and if not it pays $t_j$ as today. The design is not truthful: consumers pay as bid, so they may bid below their value, as in any pay-as-bid auction. It does not need truthfulness, only that consumers' bids fund providers' asks; \S\ref{sec:evaluation} bounds how much they can fund today.

\paragraph{Running beside the current scheme.}
\label{sec:adoption}
A maker that switched entirely to relying on builders participating in the auction would lose access to blocks won by other builders, so we propose running the auction alongside existing builder arrangements.
The maker continues sending updates to its existing builders and also sends them to builders participating in the auction. The pool activates the auction rules when the block's fee recipient appears on the maker's published list. In other blocks, it ignores the auction-specific fields and executes swaps under existing arrangements. A taker can thus submit one transaction that works under either scheme, allowing the maker to retain its existing integrations while reaching additional builders. The maker can compare the schemes using blocks from the same pool and period, identifying the applicable scheme through each block's fee recipient. The maker must add its off-chain volume fees to this comparison. Existing builders can also join the auction and use it in blocks where it pays more, and takers can bid under both schemes while paying only under the scheme that includes their transaction (Appendix~\ref{app:both}).

\section{Cost Comparison and Adoption Incentives}
\label{sec:evaluation}

\paragraph{Comparing costs across chains.} A taker's all-in cost is its half-spread against the reference price plus what its transaction pays the block producer, per dollar of notional and weighted by notional, on quiet flow as in~\cite{solmaz2026active}, which approximates flow that carries no information the maker must price. The base fee is burned and the same for every venue on the chain, so it is left out. For other chains we have only half-spreads, which exclude priority fees and tips, so their all-in cost is lower bounded by the reported half-spreads. Note that the estimates differ across chains in sample period and token pair, so this cannot be taken as a direct cross-chain comparison, although restricting attention to quiet flow reduces the influence of short-run price movements.

\begin{table}[t]
\centering
\caption{Taker cost on quiet flow, bp of notional. Ethereum: WETH/stablecoin PropAMMs. Other chains: half-spreads from~\cite{solmaz2026active}, also notional-weighted, against a different reference and period.}
\label{tab:venues}
\setlength{\tabcolsep}{4pt}
\begin{tabular}{llrrr}
\toprule
venue & transactions & half-spread & to block producer & all-in \\
\midrule
Ethereum PropAMMs & single-swap & 0.47 & 0.57 & 1.04 \\
\midrule
Base PropAMMs & & 1.26 & n/a & $\ge$1.26 \\
Base AMMs & & 1.38 & n/a & $\ge$1.38 \\
Solana PropAMMs & & 0.26 & n/a & $\ge$0.26 \\
Solana AMMs & & 2.59 & n/a & $\ge$2.59 \\
Monad PropAMMs & & 1.62 & n/a & $\ge$1.62 \\
Monad AMMs & & 8.60 & n/a & $\ge$8.60 \\
\bottomrule
\end{tabular}
\end{table}

\paragraph{Comparing costs with Uniswap v3.} On Ethereum we can add the payment to the builder for AMM takers too. We compare quiet single-swap transactions on PropAMMs with those on two Uniswap v3 pools (0.05\% USDC/WETH and WETH/USDT), all-in and weighted by notional. For trades under \$100k, PropAMMs cost 0.84\bps{} against 1.86\bps{} on Uniswap v3, and less in each size bucket: 11.7 against 49.8\bps{} under \$1k, where the priority fee dominates, 1.6 against 2.6\bps{} at \$1k--\$10k, and 0.41 against 1.07\bps{} at \$10k--\$100k. Above \$100k one \$4.08 million Uniswap v3 fill at 342\bps{} sets the average; without it Uniswap v3 costs 1.29\bps{} against 2.13\bps{} on PropAMMs, so we make no claim for large trades. Uniswap v3 half-spreads include its 5\bps{} pool fee but are lower, because much of its volume is arbitrage that trades when the pool price is off the reference.

\paragraph{Potential lost flow to other venues.}
Over the 30-day sample period, two Uniswap v3 pools (0.05\% WETH/USDT and 0.05\% USDC/WETH) carried \$2.08 billion of WETH/stablecoin notional against \$484 million on PropAMMs, and \$401 million against \$71 million on quiet single-swap flow. Part of that flow may stay away because of the cost of inclusion and position, although we do not provide an estimate of how much. Builders without maker integrations built 14.3\% of blocks but carried 56 fills, and their blocks carry 36\% as much Uniswap v3 notional per block as the integrated builders'. If PropAMM flow there scaled the same way, it would be \$29 million over 30 days, 6\% of PropAMM notional, and at most \$81 million (17\%) at the integrated builders' rate. These figures illustrate the volume that might become accessible through additional builders, assuming makers can send them updates and takers route trades through them. Whether existing builder agreements permit this is unknown. Running the auction alongside current arrangements could provide access to these builders while preserving existing integrations.

\paragraph{Adoption incentives.}
Running the auction alongside existing arrangements allows the maker to retain its current builder integrations while seeking additional flow. If the additional volume reaches the estimates above and earns the observed notional-weighted half-spread of 0.74\bps{}, it would generate approximately \$2.1k--\$5.9k in spread revenue over 30 days. The maker could also save on volume fees paid to participating builders, although these fees are not public. For a participating builder without an existing maker integration, applying the observed single-swap payment rate of 0.58\bps{} to the lower volume estimate gives approximately \$1.7k in gross payments. Its earnings would depend on rebates and its bid to the proposer. Under the observed average pass-through rate (\S\ref{sec:proposer}), it would retain about 30\% of payments before accounting for any additional rebate expense.

For an incumbent such as Titan, adoption must compensate for any revenue it gives up. Our estimated upper bound on its current early-position premium is $\Pi = \$15.8$k over 30 days. Under the auction, it receives consumer bids $C$ and pays rebates $R$. Holding revenue from existing flow otherwise fixed, and writing $\Delta V$ for the additional volume, and $f$ for the maker's volume fee and $t$ for taker payments to the builder, both per dollar of that volume, the incumbent is no worse off when $C-R+(f+t)\Delta V \geq \Pi$, or $\Delta V \geq (\Pi-C+R)/(f+t)$, and better off above that volume. In the worst case the incumbent receives no consumer bids ($C=R=0$) and no maker fee on the added volume ($f=0$), and $\Pi$ is at its upper bound. The required additional volume is then at most about \$272 million at $t=0.58$\bps{}, or 89\% of Titan's observed \$305 million; since $\Pi$ covers all token pairs and the \$305 million only WETH/stablecoin, this ratio is also overstated. A maker fee of 0.5\bps{} on the added volume lowers the required volume to \$146 million (48\%), and 1\bps{} to \$100 million (33\%). Applying the same proposer pass-through rate (\S\ref{sec:proposer}) to both the lost premium and the additional taker payments leaves these figures unchanged.

This calculation assumes that fees on existing flow are unchanged. If joining also reduces the incumbent's volume fee on retained trades, the resulting revenue loss raises the required volume. Lower maker fees therefore benefit the maker while increasing the additional volume needed to attract the incumbent. An incumbent that retains its current arrangements can instead face competition from builders offering the auction. Appendix~\ref{app:pareto} discusses the conditions under which each participant is no worse off.

\subsection{Future Work}
\label{sec:future}
Our sample covers 30 days in the testing phase of Titan's scheme, when its fees were discounted; measuring payments again once its fee schedule is published would show whether they change. We do not observe non-ETH payments or the off-chain volume fees makers pay, and data from makers or builders would complete the measure of cost. The auction has not been deployed. Run beside today's scheme, it would let a maker compare the two per slot, but a builder in both schemes chooses between them in each slot, so that comparison must correct for selection. Whether the incumbent joins depends on whether retained auction revenue and added volume make up for the premium it gives up; a deployment would measure both.

\section{Conclusion}
\label{sec:conclusion}

PropAMMs on Ethereum depend on builders to place the maker's update before the first trade against that update, and those builders are paid by both sides: makers pay a fee on fills off chain, and takers pay priority fees and direct transfers on chain. Part of what takers pay buys the early position after the update. Later fills face higher execution costs as the notional traded ahead of them increases, and takers that trade later receive nothing. We propose a two-sided market for that position, run by the builder under rules the maker sets and its pool checks: consumers bid for rank, providers receive their requested rebates from those bids, and the builder keeps the rest. The design is meant to run beside today's scheme, so that a maker keeps its current builders while it compares the two per slot. Our proposal may also apply to other DeFi applications in which an application's state update must come before its users' trades. By pricing both the demand for early execution and the willingness to trade later, the design gives takers a way to share the value of priority through bids and rebates.

\bibliographystyle{splncs04}
\bibliography{refs}

\appendix
\renewcommand{\theHsection}{appendix.\Alph{section}}
\section{Venues, Decoding Rules and Checks}
\label{app:venues}

\paragraph{Venues.} Every venue emits the same \texttt{Swapped} event, with sender, input and output tokens and amounts, and recipient; a log is a fill only when its emitter and topic match one reviewed rule exactly. Table~\ref{tab:venuelist} lists the venues, how each was identified, where its updates come from, and its mean taker markouts; Table~\ref{tab:classes} gives markouts by taker class.

\begin{table}[ht]
\centering
\caption{The nine deployments across eight venues: WETH/stablecoin fills over 30 days, identity, update source, and taker markout in bp at the fill and 60\,s later, as the mean of the 30 daily means (standard error of the daily means). Updates marked ``not decoded'' leave the venue's fills unpaired; markouts do not need pairing. $^a$FermiSwap's pricing engine, identified from BuilderNet's description; its ABI is not verified. $^b$Metric prices from an oracle. ``Sourcify exact'': exact source match; ``listings'': named in venue listings, contract unverified.}
\label{tab:venuelist}
\setlength{\tabcolsep}{1.5pt}
\footnotesize
\begin{tabular}{lrllrr}
\toprule
venue & fills & identity & update source & 0\,s & 60\,s \\
\midrule
FermiSwap & 43,170 & verified ABI & engine log$^a$ & $-0.51$ (0.07) & $-0.64$ (0.12) \\
El Zorro & 9,316 & Sourcify exact & ERC-8324 & $-0.79$ (0.22) & $-0.17$ (0.28) \\
Tempest & 7,626 & listings & ERC-8324 & $-0.49$ (0.03) & $-0.32$ (0.09) \\
Metric & 2,811 & Sourcify adapter & not decoded$^b$ & $0.00$ (0.03) & $-0.16$ (0.16) \\
bopAMM & 1,772 & Sourcify exact & ERC-8324 & $-0.80$ (0.09) & $-0.64$ (0.23) \\
Park & 1,537 & Sourcify proxy & not decoded & $-0.66$ (0.14) & $-0.63$ (0.45) \\
Goliath & 1,426 & Sourcify exact & not decoded & $+0.40$ (0.08) & $-0.37$ (0.67) \\
Kipseli & 1,326 & Sourcify exact & ERC-8324 & $-0.72$ (0.05) & $-0.38$ (0.26) \\
bopAMM, earlier & 843 & Sourcify exact & not decoded & $-0.58$ (0.05) & $+0.24$ (0.31) \\
\bottomrule
\end{tabular}
\end{table}

Metric's WETH/USDC fills fall on ten days in September, and Goliath was live for the last four days; neither is enough to separate the venues' pricing. About 4\% of \texttt{Swapped} logs come from contracts we could not identify, and are left out.

\begin{table}[ht]
\centering
\caption{WETH/stablecoin fills by taker class: the taker-signed CEX move in the 12\,s before the block, the share of fills after a move of more than 0.5\bps{} that trade against it, and markouts in bp as the mean of the 30 daily means. Classes with few fills are omitted.}
\label{tab:classes}
\setlength{\tabcolsep}{4pt}
\footnotesize
\begin{tabular}{lrrrrrr}
\toprule
class & fills & move & against & 0\,s & 60\,s & 300\,s \\
\midrule
all fills & 69,827 & $-1.84$ & 78.5\% & $-0.45$ & $-0.57$ & $-0.74$ \\
unverified contract, called directly & 37,098 & $-2.67$ & 86\% & $-0.33$ & $-0.45$ & $-0.59$ \\
aggregators & 17,241 & $-1.02$ & 69\% & $-0.43$ & $-0.51$ & $-0.66$ \\
CoW settlement & 5,301 & $-0.18$ & 52\% & $-0.78$ & $-0.83$ & $-0.86$ \\
unverified contract, other path & 4,914 & $-1.51$ & 72\% & $-0.59$ & $-0.55$ & $-1.13$ \\
ERC-4337 EntryPoint & 2,891 & $-0.37$ & 77\% & $-0.95$ & $-1.25$ & $-0.37$ \\
EIP-7702 delegated account & 2,242 & $-1.96$ & 89\% & $-0.44$ & $-0.64$ & $-0.78$ \\
\bottomrule
\end{tabular}
\end{table}

\paragraph{Checks.} For each venue, the event's amounts match the token transfers in a sample of about 16,000 fills. Xatu's native transfers match call traces for all 4,901 transactions of one 1,000-block chunk. Payments to builders, computed by the pipeline, match an independent computation from the raw files to the wei for all 2,557 fill transactions of 2026-10-05. The proposer payment, taken as the block's last transaction when the fee recipient sends it, equals the value the relays report for all 734 such blocks in one chunk.

\paragraph{Sealing.} Markouts at horizon 0 use the slot start, but a fill is priced when its block is built. On 2026-10-05 and 2026-10-09 five relays' data APIs had received 98\% of the winning blocks with fills, a median 1.0\,s after the slot start (10th to 90th percentile 0.9 to 2.6\,s). Priced at the first receipt, the mean markout is $-0.68$ against $-0.64$\bps{} at the slot start on 2026-10-05, and $-0.63$ against $-0.56$\bps{} on 2026-10-09.

\paragraph{Atomic arbitrage.} In the week of 3--9 October, of the transactions of unverified contracts called directly, 99\% trade the contract's own inventory (the signer moves no tokens), 74\% end with no token lost and a gain, and 89\% also swap on a Uniswap, Curve or Balancer pool; for EIP-7702 delegated accounts the last two figures are 87\% and 97\%. The test ignores native ETH and payments to the builder, and covers one week.

\section{Design Details}
\label{sec:lastlook}

\paragraph{Last look.} ERC-8324 lets a maker's update depend on the state of the block through its reactive (ERC-1271) path~\cite{erc8324}. A maker that sees a consumer's trade before its update can move its price against it, as in foreign-exchange last look~\cite{oomen2017lastlook,cartea2019lastlook}. The menu fixes one of three rules:
\begin{itemize}[nosep]
  \item the maker learns only that an eligible trade is pending, not its direction or size;
  \item the trade executes against any update no older than a bound, with no window after the trade is accepted;
  \item the maker may update, but the fill uses the new price whichever way it moved, and the maker may not reject inside the window.
\end{itemize}
In each case the taker's signed minimum output bounds its loss. Which rule makers accept is open.

\paragraph{Taker protections.} Each taker's signed minimum output limits the execution price it accepts. The maker publishes the auction rules in advance, and the pool checks the ordering of included swaps. The depth $D$ used to calculate the early window must match the liquidity quoted in the maker's update, allowing this consistency to be checked against the update's state. Quote revisions remain subject to the published last-look policy. Takers who submit neither a bid nor a rebate ask execute after consumers and may therefore face different execution prices from those under existing arrangements.

\section{Running in Both Schemes}
\label{app:both}
\paragraph{A builder in both schemes.} A builder that is listed and also serves today's scheme can build with a listed and an unlisted fee recipient and, in each slot, submit the block that pays it more. The listed block pays it $C - R$, the priority fees of trades that happen only under the menu, and any fee the maker pays listed builders; the unlisted block pays it the takers' direct transfers for the early position and the volume fee. The builder uses the menu in a slot only when the first is larger, and it joins the list only if it is at least as well off as today. The menu can still win where it brings fills that today's scheme does not: providers that trade only when refunded, and flow that may stay away at today's cost (\S\ref{sec:evaluation}). The maker can also pay part of $R$ from the volume fee it no longer pays on listed blocks, so that providers are refunded while the builder keeps more of $C$. Once the maker has this outside option, it can also push down the volume fee it pays today's builders. If the builders of today's scheme, which built 86\% of blocks, hold the fee together, that option is the 14\% of blocks they do not build, and adoption needs one of them to break ranks. Because the builder picks the scheme by its own payoff, a comparison of its blocks shows where each scheme paid it more, not the effect of the design.

\paragraph{Takers in both schemes.} A taker need not choose either. A transaction can read the block's fee recipient and the maker's list, so a consumer can sign a bid that applies in listed blocks and send a direct transfer only in unlisted ones: it bids in both auctions and never pays twice. A provider's payment statement must hold in the block that includes it, so a transfer sent only in unlisted blocks does not raise the cap on its rebate. Providers gain only under the menu but cannot bring it about, since their rebates lower the builder's payoff from the listed block unless their trades would not happen otherwise. In an unlisted block every taker trades as today, so signing still costs nothing beyond the gas to read the fee recipient and the list, which we do not measure.

\label{app:pareto}
Table~\ref{tab:pareto} compares the design with today's scheme. In place of incentive compatibility, participation is voluntary for the maker and each builder, and the pool's order check leaves exclusion as a listed builder's main deviation.

\begin{table}[t]
\centering
\caption{Who is no worse off than under today's scheme, and the measured input.}
\label{tab:pareto}
\setlength{\tabcolsep}{3pt}
\footnotesize
\begin{tabular}{L{2.0cm}L{5.4cm}L{3.9cm}}
\toprule
party & no worse off when & measured input \\
\midrule
early takers & their bid is at most what they now pay for the early position & premium: at most 22\% of payments at Titan and BuilderNet, 30\% at Quasar (Table~\ref{tab:earlyvalue}) \\
later takers & always: a funded ask is a refund, an unfunded one leaves today's trade & fade by venue (\S\ref{sec:execution}) \\
new takers & the lower, published cost brings them in & quiet single-swap flow on Uniswap v3: \$401M \\
maker & recovered flow and the fee saved are positive; no fills are lost side by side & \$29--81M of flow in unserved slots \\
listed builder & serving the pool beats its other uses of the position & \$1.7k of payments on recovered flow \\
incumbent & may decline; joins if $\Delta V \ge (\Pi - C + R)/(f+t)$ & $\Pi \le \$15.8$k; +89\% volume \\
proposer & $C - R$ plus payments on new flow are at least today's payments for the early position & 70\% of payments reach it \\
\bottomrule
\end{tabular}
\end{table}

\end{document}